# Experimental validation of 4H-SiC as a high-power field emission material

**Salvador Barranco Cárceles**[1,2,*] **, Anthony Ayari**[1]**, Pascal Vincent**[1]**, Elias Aguili**[1]**, Peter Lomax**[2]**, Aquila Mavalankar**[3]**, and Ian Underwood**[2]

[1]*Université Lyon 1, CNRS, Institut Lumière Matière, UMR5306, F-69100, Villeurbanne, France*

[2]*University of Edinburgh, School of Engineering, Edinburgh, Scotland*

[3]*Adaptix Imaging Ltd., Oxford, England*

[*]Corresponding Author: salvador.barranco-carceles@univ-lyon1.fr, s.barranco.carceles@gmail.com

## ABSTRACT

Applications such as stationary digital tomosynthesis require field emitters that deliver tens of microamperes per tip without failing. Silicon carbide (SiC) has long been proposed for this role on due to its high melting point, high thermal conductivity, and compatibility with silicon microfabrication. However, the case for it has rested on either single-parameter figures of merit or on measurements of SiC nanowire forests and tip arrays whose geometry have not been faithfully compared with other reference materials (e.g., silicon (Si)). Here we close both gaps: a) using a recently reported 3D thermal-field emission model for semiconductors, we simulate the same pillar-like emitter in n-type Si and n-type 4H-SiC and predict that 4H-SiC should sustain between 4 and 10 times more current before thermal failure or vacuum breakdown (VBD); b) we then test the prediction on nine Si and nine 4H-SiC emitters milled to the same geometry by $Ga^+$ focused ion beam, with three of each material subsequently finished by $He^+$ and three by $Ne^+$ broad ion milling. Every 4H-SiC emitter outperformed its silicon counterpart, by a factor of 4 to 10 (mean ≈7), in quantitative agreement with the simulations. We also observed that the two materials failed differently: silicon emitters melted and collapsed, whereas the 4H-SiC emitters were destroyed by a violent VBD event. This suggests that silicon reached an intrinsic material limit while 4H-SiC was limited by the experimental conditions, and that further gains are available from improved vacuum and surface cleaning.

## I. INTRODUCTION

One of the main metrics for most vacuum electron sources is the current an individual emitter can deliver before it is destroyed [1]. The emitter destruction is generally preceded by thermally activated surface diffusion driven by Joule and Nottingham heating [2], followed by a vacuum breakdown event [3]. Raising the tip current limit is both a material and geometry problem.

Silicon carbide has been a promising candidate for two decades. Compared with silicon it has roughly twice the melting temperature (3100 K against 1690 K) and a thermal conductivity 2.6 times higher (3.95 against 1.5 W $cm^{-1}$ $K^{-1}$). It is also chemically and radiation hard, and it is a mainstream power-electronics substrate that can be processed with equipment and know-how borrowed from silicon microfabrication.

The case for SiC has nonetheless remained weakly supported, for two distinct reasons. First, the theoretical argument has been based in figures of merit such as melting point and thermal conductivity. Utsumi proposes a simple expression for the maximum current density a metal can sustain before thermal failure, $j_{\text{max}} = (\sqrt{2} \cdot T_{\text{m}} \cdot \sigma \cdot \kappa)/h$, where $T_{\text{m}}$ is the melting temperature, $\sigma$ the electrical conductivity (we use the same for both substrates), $\kappa$ the thermal conductivity and $h$ the emitter height [4]. Applied to a set of high-power semiconductors 4H-SiC ranks first, with an expected current ratio of ×2.22 over silicon. The estimate is useful for triage but the expression was developed for metals, assumes bulk transport, and ignores band bending, doping, and surface states.

Second, the experimental record is not comparable. Reported SiC emitters are nanowire forests, arrays of small moulded tips, or porous towers [5], [6], [7], [8]. Forest cathodes do not report emitter polytype or the number of simultaneously active tips, so a per-emitter current cannot be recovered; nor can a nanowire forest or porous tower be reproduced in silicon with matched geometry. The highest single-emitter current we are aware of for SiC is 1 µA DC (6 µA pulsed) from a single nanowire [7], which we will use as a reference.

The structure of the manuscript is as follows. In Section II we describe how we use the 3D thermal-field emission model for semiconductors recently reported by Barranco Cárceles *et al.* [9], [10] to simulate a single emitter geometry in n-type Si and n-type 4H-SiC. In Section III we explain how to fabricate that same geometry in both materials by focused ion beam (FIB) milling. Section IV describes how we tested the emitters side by side under identical conditions. In Section V we present the results and discuss their interpretation. Section VI gathers the conclusions and future work.

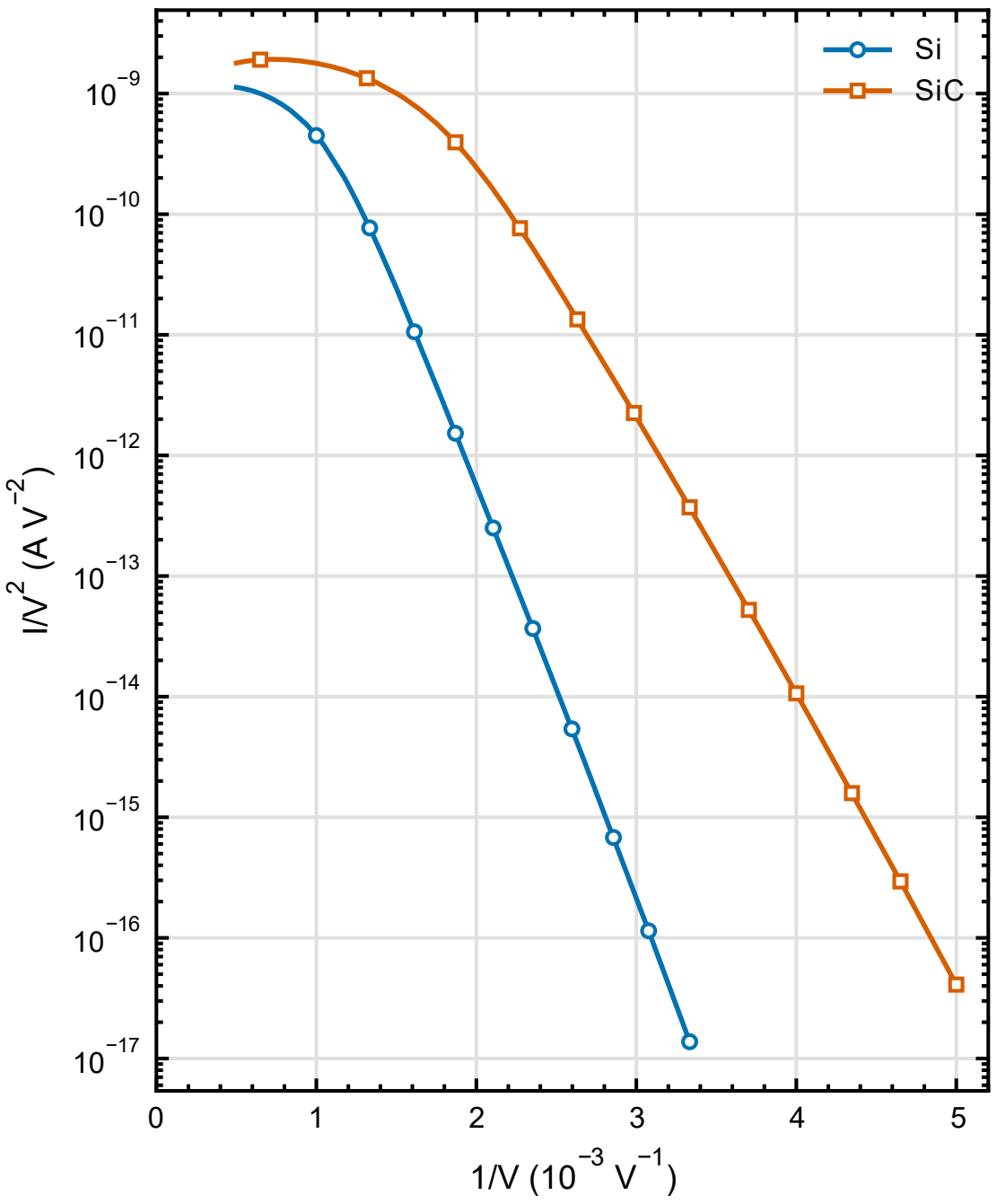

Figure 1: Simulated I–V curves in FN coordinates for the same geometry in n-type 4H-SiC and n-type Si.

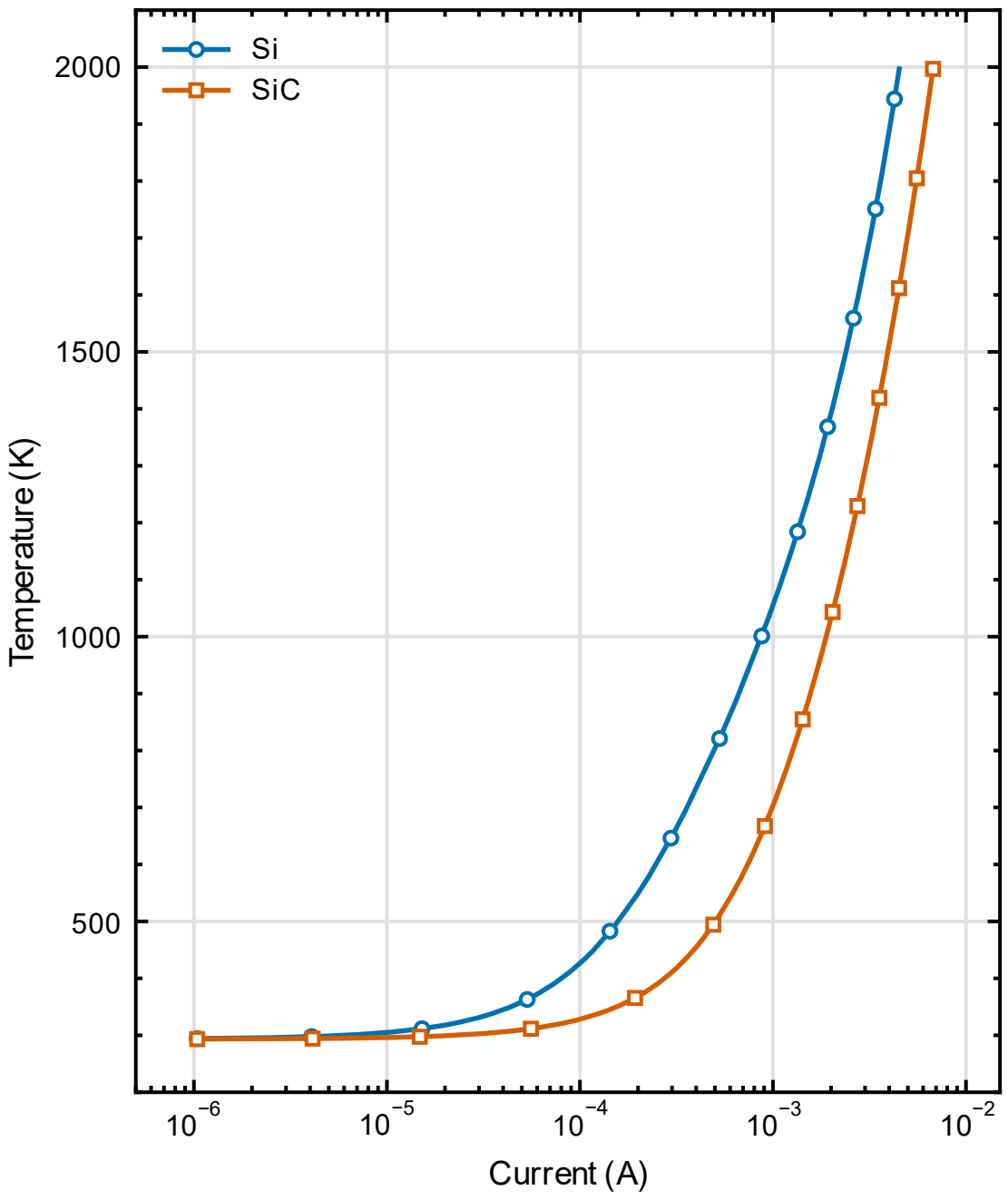

Figure 2: Simulated maximum temperature of the emitter as a function of total emitted current for Si (blue line with circles) and for 4H-SiC (orange line with squares).

## II. SIMULATED EMISSION LIMITS OF Si AND 4H-SiC

The simulations use the 3D self-consistent thermal-field emission model described in [9] and [10], in which GETELEC-2 supplies the emission boundary conditions (emitted current density and Nottingham heat) to a finite-element solver that resolves Poisson’s equation, the band structure, drift-diffusion transport with Shockley–Read–Hall recombination beyond the zero-current approximation, and the heat-transfer equation with Joule, Nottingham, and radiative terms. The three couplings are iterated to convergence at each voltage step as the bias is ramped from 0 V. The model reproduces the saturation plateau and its temperature dependence for arbitrary axisymmetric geometry and doping levels [10].

Here it is applied to a pillar-like emitter with the dimensions of the fabricated devices (Sec. III), simulated once with 4H-SiC parameters ($\chi$ = 3.1 eV, $E_g$ = 3.3 eV, $\kappa$ = 3.95 W $cm^{-1}$ $K^{-1}$) and once with Si parameters ($\chi$ = 4.05 eV, $E_g$ = 1.1 eV, $\kappa$ = 1.5 W $cm^{-1}$ $K^{-1}$), n-type in both cases with resistivity equal to 0.01 $\Omega \cdot$ cm, and the same mesh, domain size, and boundary conditions (mesh and domain convergence were verified). The model predicts that 4H-SiC yields more current than Si at any given voltage (Fig. 1). 4H-SiC also saturates more strongly, as expected from its wider bandgap and correspondingly scarcer carrier supply.

The quantity that we are interested on is not so much what is the current at a fixed voltage, but the temperature difference, at a given emitted, current between 4H-SiC and Si. Certainly, it is desired to have a higher current at a lower extraction voltage in order to reduce the power to be dissipated, but the analysis in semiconductors becomes complicated because of the many self-consistent effects that take place [10]. The results of that complex simulations are summarised in the I(T) curves in Figure 2 and they show that for the same geometry, the temperature difference can reach several hundreds of Kelvin. While those temperatures cannot be trusted quantitatively, because the thermal component of the simulations has not been experimentally validated, two things can put forward: 4H-SiC is at a consistent lower temperature and that a set of criteria can be established for experimental comparison.

*Criterion 1 — empirical silicon failure current.* Silicon emitters of this class are observed to fail at $I_{\mathrm{Si}} \approx 50$ µA [11]. The simulation places the maximum apex at $T \sim 365$ K at that current. A 4H-SiC emitter of identical geometry reaches 365 K at $I_{\mathrm{SiC}} \approx 190$ µA, a ratio of ×3.8. This is a conservative lower bound, since it is not physically reasonable for an emitter to fail at essentially room temperature; it reflects the fact that real silicon emitters fail for reasons additional to bulk heating and the uncertainty of the model to predict accurate temperatures.

*Criterion 2 — Gomer’s rule.* Gomer established empirically that an emitter under high field begins to deform plastically, and shortly afterwards fails, at $T_{\mathrm{max}} \approx 0.3 \cdot T_{\mathrm{melting}}$ [12]. This gives $T_{\mathrm{max}} = 506$ K for Si and 901 K for 4H-SiC. Reading the corresponding currents from Fig. 2 gives $I_{\mathrm{Si}} = 166$ µA and $I_{\mathrm{SiC}} = 1.56$ mA, a ratio of ×9.4.

Both criteria exceed Utsumi’s ×2.72 ratio, and bracket the expected advantage of 4H-SiC at ×4 to ×10. The spread is not a failure of precision but a statement about which physical limit is binding: the lower figure applies if failure is set by whatever mechanism terminates silicon emission at 50 µA, the upper if failure is genuinely thermal.

## III. EMITTER FABRICATION

SiC is chemically inert, which is part of its appeal as a potential stable emitter and the main obstacle to machining it [13]. Plasma etching recipes that produce sharp monolithic silicon tips do not transfer, and this is why most reported SiC emitters are grown rather than machined. Since the whole point of the experiment is geometric equivalence, we used $Ga^+$ FIB milling, which is “material-agnostic” to first order and offers nanometre control of the apex [8], [14].

Table 1: Geometry of the emitters (mean over three emitters per group, with standard deviation).

| Material | Finish | Apex radius (nm) | Height (µm) | Cone half-angle (°) |
| --- | --- | --- | --- | --- |
| Si | $Ga^+$ | 70.0 ± 3.5 | 15.71 ± 0.15 | 5.14 ± 0.31 |
| | $Ne^+$ | 75.0 ± 4.0 | 15.52 ± 0.11 | 6.20 ± 0.03 |
| | $He^+$ | 75.0 ± 5.0 | 16.08 ± 0.42 | 4.82 ± 0.31 |
| 4H-SiC | $Ga^+$ | 60.0 ± 5.0 | 15.81 ± 0.05 | 7.24 ± 1.07 |
| | $Ne^+$ | 62.5 ± 7.5 | 15.18 ± 0.05 | 7.00 ± 0.34 |
| | $He^+$ | 62.5 ± 2.5 | 15.74 ± 0.46 | 7.36 ± 0.03 |

Emitters were milled in a Zeiss Cross Beam 550 FIB-SEM at 30 kV. The measured SiC milling rate is about half that of Si at 30 nA, so beam dwell doses were rescaled per material; simple dose scaling is not sufficient because redeposition and the Gaussian tails of the beam differ, and the final two steps were re-optimised empirically for each substrate. The pattern is a concentric full arc of decreasing inner radius, beam current and dose (30 nA → 3 nA → 100 pA → 50 pA), which exploits the beam profile to sharpen the tip as milling proceeds.

$Ga^+$ milling implants gallium and amorphises the first tens of nanometres of the apex. SRIM [15] simulations put the implantation peak within ≈50 nm of the surface and predicts dose densities high enough to degenerate the material, which both are unacceptable for surface sensitive measurements. Thermal annealing was attempted at 1000–1100 °C, but it grew parasitic structures that destroyed the emitters. Instead, the tips were finished by broad ion milling in a Zeiss Orion NanoFab with $He^+$ or $Ne^+$, whose lighter mass removes the damaged layer with far less lattice disruption and for which degeneracy is not expected.

Nine emitters were produced in each material: three left as $Ga^+$-finished, three finished with $He^+$ and three with $Ne^+$. The purpose of the three groups is twofold: 1) isolate substrate material performance from the machining approach, and 2) to ensure the material comparison rests on populations rather than on a single pair of tips. Geometries are summarised in Table I. Across the whole set, the emitters have an apex radius of 67.5 ± 6.1 nm, a height of 15.7 ± 0.3 µm, and a cone half-angle of 6.3 ± 1.0°.

## IV. EXPERIMENTAL METHOD

The emitters were tested inside a Tescan Clara SEM, which serves simultaneously as the vacuum chamber and as an in-situ inspection tool, allowing the same emitter to be imaged after every conditioning cycle. The base pressure was in the range $5 \times 10^{-7}$ to $5 \times 10^{-6}$ Torr. The sample was mounted at 45° on a three-axis piezoelectric nanomanipulator (Attocube, driven by an ANC300), which allows each emitter of the array to be brought into position without breaking vacuum (Fig. 3). The anode is a tungsten ball of ≈10 µm diameter, formed by electropolishing and then short-circuiting a 150 µm W(110) wire; a ball rather than a sharp tip was chosen because it acts as a heat reservoir (surviving high incident electron currents) and because it results in a more inform electric field in the surroundings of the emitter. The voltage was applied to the anode with a Stanford PS350 and the emitted current was measured at the cathode with an in-house amplifier of ≈10 pA resolution, logged in LabVIEW.

Every emitter received the same experimental protocol: the tip and ball were aligned visually in the SEM; the voltage was raised in 10 V steps until emission turned on (defined as $i > 10$ pA); the emitter was then conditioned by raising the maximum potential in 100 V increments, with 5 sub-steps (20 V each), and a dwell time of 60 s for each sub-step. When a new +100 V increment was achieved, three I–V curves were recorded. This cycle was repeated until the emitter failed; point at which post-mortem inspection was done with the SEM.

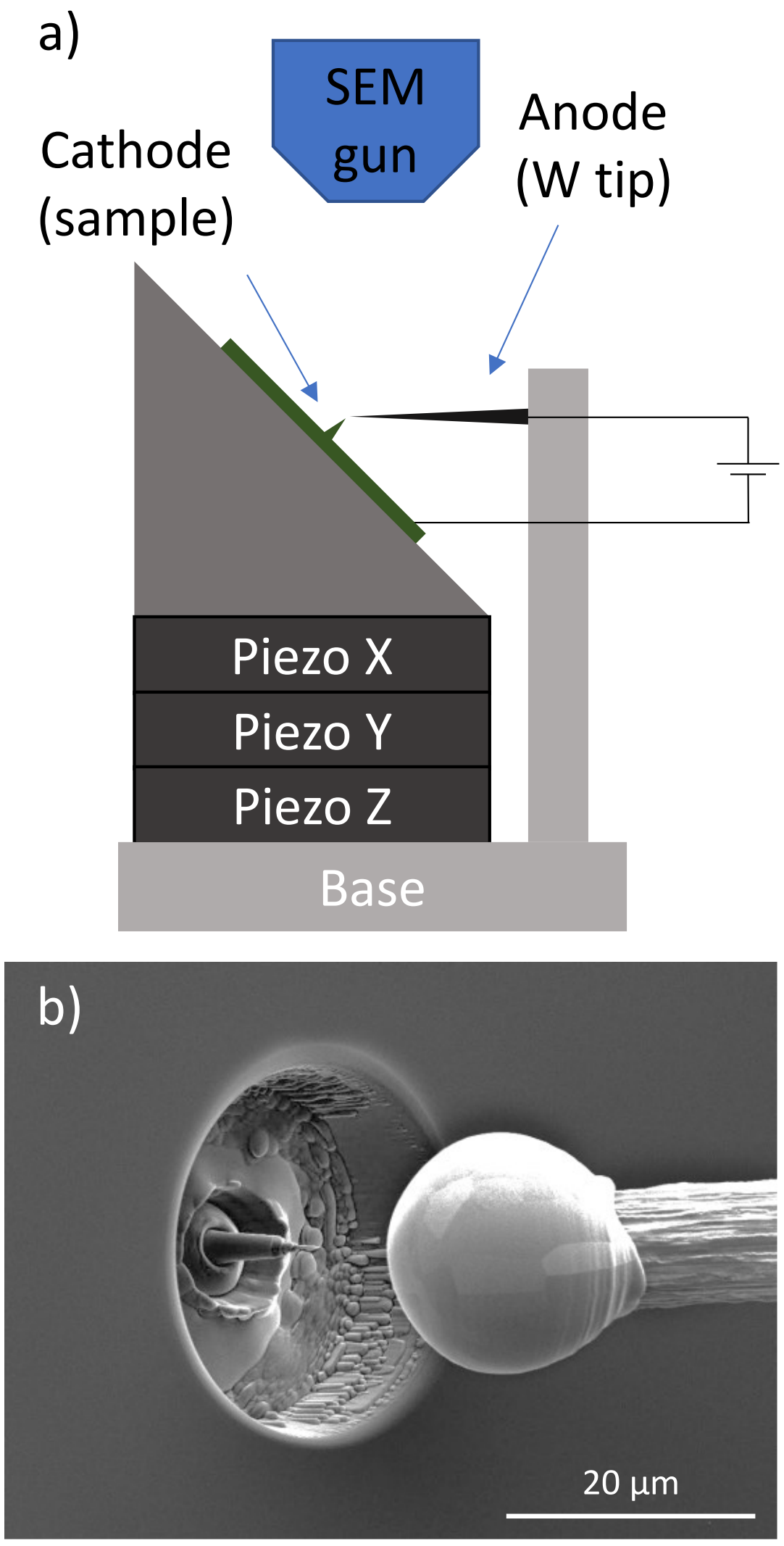

Figure 3: a) Schematic of the three-axis manipulator, with the sample at 45 degrees to the plane of the SEM and the fix anode. b) Detail of a typical emitter aligned with a tungsten ball that acts as the anode.

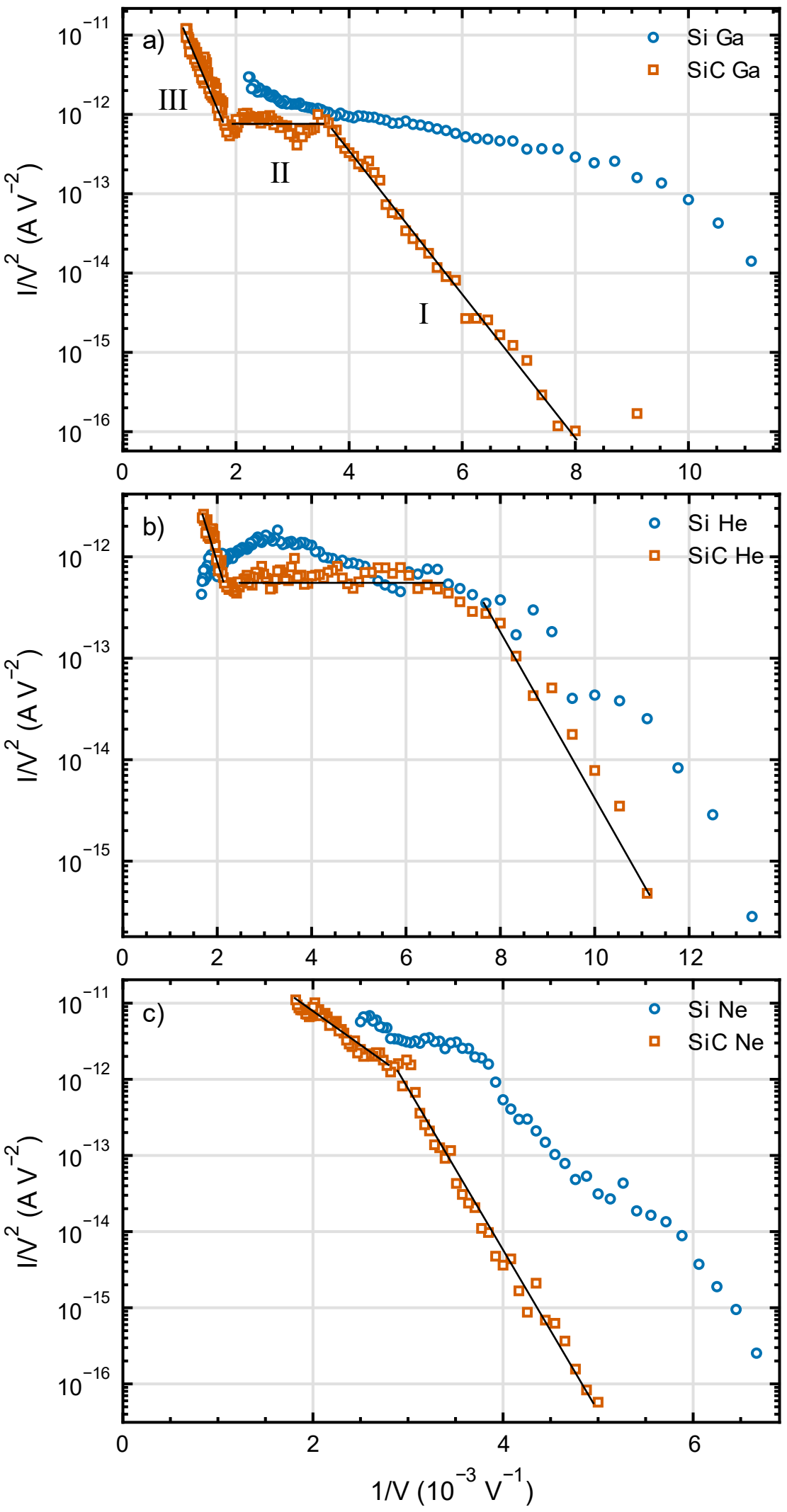

Figure 4: Averaged experimental I–V curves in FN coordinates for “twin” n-type 4H-SiC (orange squares) and n-type Si (blue circles). a) Samples finished with $Ga^+$ with marked saturation is the 4H-SiC sample. b) Similar to a) but with $He^+$ finished samples, where the saturation is stronger and also observable for Si. c) $Ne^+$ samples, without saturation but slope change in both materials. The regions are highlighted with blacklines and labelled with Roman numbers.

# V. RESULTS AND DISCUSSION

## A. Current ratio

Figure 4 shows the averaged I–V curves, in FN coordinates, for the three emitters of each group, recorded immediately before failure. The result is unambiguous and holds for all three surface finishes: every 4H-SiC emitter delivered more current than its Si counterpart. Taken over the common measurement range, the ratio of the final recorded current lies between ×4 and ×10 with a mean of ≈7.

This sits squarely inside the ×3.8–×9.4 window predicted in Sec. II, from a model calibrated on entirely independent data. Together with the agreement over four decades of current between the same model and the germanium measurements of Shepherd and Peria [16], this supports the use of the model for numerical prediction rather than merely qualitative reasoning. And yet, a few points are to be brought into discussion: firstly, the model predicts emission from 4H-SiC at lower voltages than Si. However, in our experiments Si emitters are consistently emitting at lower voltages, so the opposite behaviour. We attribute this effect to the presence of contaminants in the SEM chamber (which offers poor vacuum for field emission experiments) that locally modify the electron affinity of the emitter. To test this hypothesis, we cleaned the emitters by electron bombardment from the anode and obtained a factor of ∼3 difference in current at the same voltage. How contamination accumulates at the apex and its substrate dependence on electrical properties goes beyond the scope of this study. Secondly, the modest residual geometric difference in Table I works partly against SiC (sharper apices, higher temperature at a given current) and partly in favour of it (wider cones, lower temperature at a given current), and we have not attempted to deconvolve it; however, we estimate that it cannot account for a mean factor of seven in the emitted current before failure.

Semiconductor emitters are characterised for a non-linear I-V curved that typically presents three regions [17]: region I, where the current rises exponentially as the applied voltage is increased and the slope of the rise in FN coordinates resembles a straight line; region II, called saturation, because the there is an abrupt change in slope and the current (in FN coordinates0 seems to plateau; region III, where the emitted current rises again exponentially. These three regions can be clearly observed in the 4H-SiC emitters finished with $Ga^+$ and $He^+$ (Fig. 4a an 4b), with a strong saturation where the current grows by only about a factor of two over a 200 V span. Saturation is less pronounced on the $Ne^+$-finished emitters, though a slope change is still visible above ≈250 V for Si and ≈325 V for 4H-SiC. Saturation is worth emphasising as a device feature rather than a defect: it can potentially result in near-uniform emission across an array at the few-hundred-nanoampere level over a wide voltage range, which is exactly what a diode-configuration array for s-DT needs and what metallic emitters cannot provide.

## B. Dual failure mode

Post-mortem SEM inspection of the emission sites revealed a consistent, material-dependent difference in how the emitters died (Fig. 5). The 4H-SiC emitters were destroyed explosively, leaving a crater containing SiC debris and tungsten transferred from the anode (see how the anode changes morphology between 5a and 5c), which is the signature of a large vacuum breakdown event. The Si emitters, in contrast, appear simply to have melted and collapsed onto themselves, leaving their surroundings undamaged (Fig 5b and 5d).

We propose that the distinction matters because the two mechanisms might be signature of different failure mode. Melting is an intrinsic material limit: no amount of vacuum improvement or conditioning will raise it. Vacuum breakdown is arguably a function of pressure, surface cleanliness, and conditioning history, all of which are experimentally controllable. If our interpretation is correct, the silicon emitters here were at their material limit (≈1 µA in this geometry) while the SiC emitters were limited by our setup, and the ×7 measured ratio is a floor rather than a ceiling.

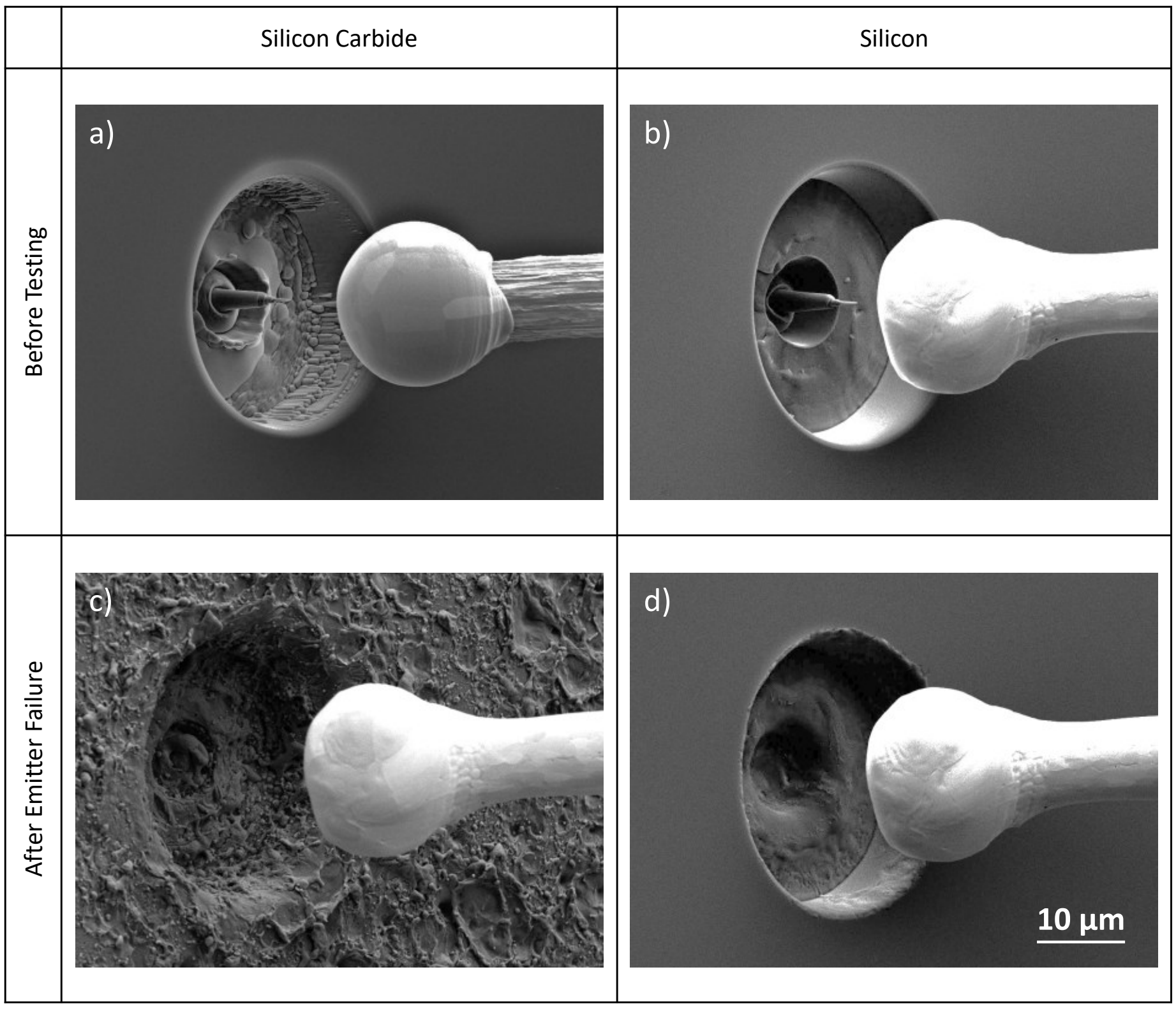

Figure 5: SEM images of a 4H-SiC a) and a Si b) emitter before failure. Post-mortem SEM inspection shows a the typical way we observed the emitters to fail: c) 4H-SiC would explode damaging both the surroundings and the anode, while d) Si would melt and collapse with minimum damage in the surroundings and apparent no damage to the anode.

We stress that this dual-mode failure, while reproducible, is suggestive rather than proven. Breakdown events last microseconds and our current record has 1 ms resolution, so we cannot resolve the transient. Confirming the mechanism requires either time-resolved current measurement or, better, measurement of the total energy distribution of the emitted electrons, whose Fermi tail gives information about the apex temperature directly and would also provide the potential drop in the semiconductor for power dissipation and Nottingham heating calculations.

## VI. CONCLUSIONS AND OUTLOOK

We have investigated numerically and experimentally the relative emission limit of 4H-SiC versus Si, closing the two gaps that have kept the case for SiC field emitters weak. On the theoretical side, a 3D self-consistent thermal-field emission model for semiconductors predicts that a 4H-SiC emitter should sustain between 4 and 10 times more current than a geometrically identical silicon emitter. On the experimental side, nine matched pairs of emitters milled to the same geometry in Si and 4H-SiC show that 4H-SiC emits 4 to 10 times, mean ≈7, more current, with no exceptions across three different ion finishes. The quantitative agreement between prediction and measurement supports the case of 4H-SiC as a high power emission material that is compatible with Si microfabrication processes. The observed dual failure mode: melting for Si, explosive breakdown for 4H-SiC, suggests that the silicon emitters reached an intrinsic limit.

We propose four lines of work to follow up this study: 1) taking the vacuum into the UHV regime ($P < 10^{-10}$ Torr) should suppress the breakdown channel that terminated the SiC emitters. 2) Replacing SEM-compatible cleaning with flash heating, laser-assisted field evaporation or field-ion-microscopy-verified surface preparation to obtain clean crystal surfaces. 3) Extending the model to include surface states, a material-specific supply function and time-dependent solutions remains the longer-term numerical goal. 4) Exploring the effect of $He^+$ implantation as way to extend the saturation regime over many tens of volts, and why $Ga^+$ and $Ne^+$ do not result in such acute saturation.

## ACKNOWLEDGMENTS

The authors acknowledge support from the Royal Society (grant INF\PHD\100025), the Royal Society of Edinburgh (Saltire Fellowship Grant No. 1956), the Agence National de la Recherche through the projects COMODES (grant ANR-22-CE09-0021), FUSSL (ANR-22-CE09-0024), and Solitube (ANR-22-CE09-0005) and, gratefully thank the "Plateforme Nanofils et Nanotubes Lyonnaise" at Claude Bernard Lyon 1 University

## AUTHOR DECLARATIONS

**Conflict of Interest.** The authors have no conflicts to disclose.

## DATA AVAILABILITY

The data that support the findings of this study are available from the corresponding author upon reasonable request.